\documentclass[a4paper,11pt]{article}
\usepackage[margin=20mm,top=22mm,bottom=22mm]{geometry}
\usepackage[T1]{fontenc}
\usepackage[utf8]{inputenc}
\usepackage[english]{babel}
\usepackage{amsmath}
\usepackage{newtxtext,newtxmath}
\usepackage{graphicx,tikz,caption,csquotes}
\usepackage[backend=biber,style=numeric-comp,sorting=none,giveninits=true,
  maxbibnames=6,minbibnames=3,doi=true,isbn=false,url=false,eprint=false]{biblatex}
\AtEveryBibitem{\clearfield{month}\clearfield{day}\clearfield{issn}}

\usepackage[hidelinks]{hyperref}
\hypersetup{pdftitle={Terahertz signatures of Non-Markovian polarization dynamics},
 pdfauthor={K. Vasin, V. Ramloll, S. Admassu, L. Prodan, S. Ghara, J. Deisenhofer, L. Chioncel}}
\date{}
\newcommand{\lcmo}{La$_{0.33}$Ca$_{0.67}$MnO$_3$}
\newcommand{\ort}{o-C$_{2}$B$_{10}$H$_{12}$}
\newcommand{\fmo}{Fe$_{2}$Mo$_3$O$_8${}}
\newcommand{\fzmo}[0]{Fe$_{1.86}$Zn$_{0.14}$Mo$_3$O$_8${}}

\title{\bfseries Terahertz signatures of Non-Markovian polarization dynamics}

\author{\parbox{0.95\textwidth}{\centering
K.~Vasin$^{1*}$, V.~Ramloll$^2$, S.~Admassu$^2$, L.~Prodan$^1$,\\
S.~Ghara$^1$, J.~Deisenhofer$^1$, L.~Chioncel$^{2,3}$\\[6pt]
\small $^1$Experimental Physics V, Center for Electronic Correlations and Magnetism, Institute of Physics, University of Augsburg, 86159 Augsburg, Germany\\[3pt]
\small $^2$Theoretical Physics III, Center for Electronic Correlations and Magnetism, Institute of Physics, University of Augsburg, 86159 Augsburg, Germany\\[3pt]
\small $^3$Augsburg Center for Innovative Technologies, University of Augsburg, 86135 Augsburg, Germany\\[6pt]
\small $^*$Correspondence: \href{mailto:kirill.vasin@uni-a.de}{kirill.vasin@uni-a.de}
}}

\begin{document}
\pdfbookmark[1]{Title and abstract}{title}
\maketitle

\begin{abstract}
The identification of Non-Markovian processes and the resulting memory effects in the dynamics of electric polarization and magnetization is of great importance for spintronic applications of magnetoelectric and multiferroic materials. We developed a phenomenological model that couples charge, spin, and lattice degrees of freedom and can reveal Non-Markovian contributions to the polarization via a single parameter. We exemplarily identified memory effects in the THz response of a magnetoelectric antiferromagnet, a colossal-magnetoresistance manganite material, and a non-magnetic molecular glass-former to show the versatility of our approach. In particular, our results open a new route to quantitatively access Non-Markovian behavior and relaxation-time distributions in the THz dynamics of magnetoelectric and multiferroic materials.
\end{abstract}

\begin{figure}[!htbp]
\centering
\begin{tikzpicture}[x=\textwidth,y=\textwidth]
\node[anchor=north west,inner sep=0] (imgA) at (0,0) {\makebox[0.31\textwidth][c]{\includegraphics[width=0.245\textwidth]{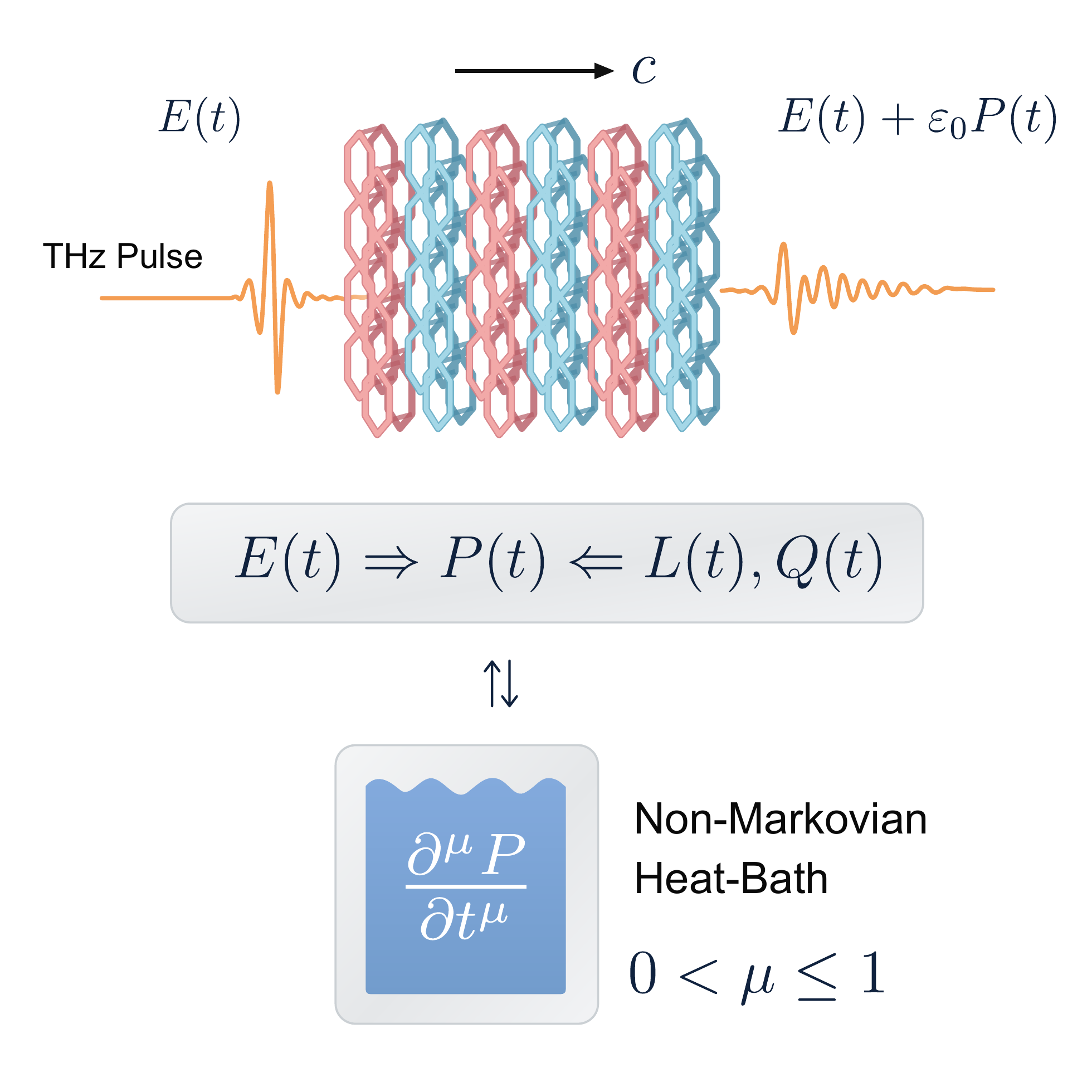}}};
\node[anchor=north west,inner sep=0] (imgC) at (0.34,0) {\includegraphics[width=0.31\textwidth]{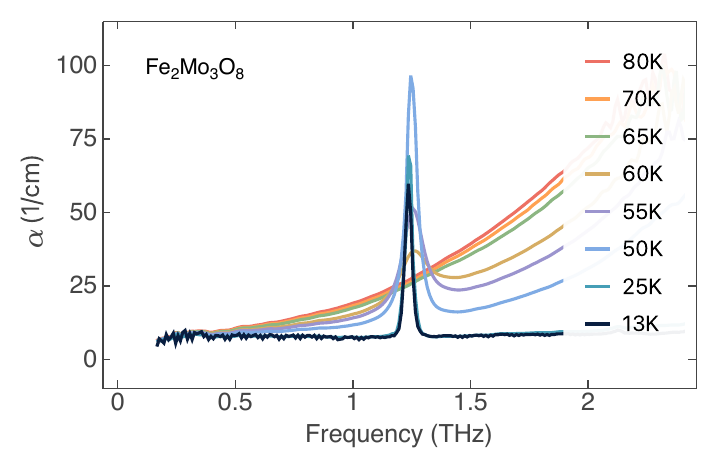}};
\node[anchor=north west,inner sep=0] (imgE) at (0.68,0) {\includegraphics[width=0.31\textwidth]{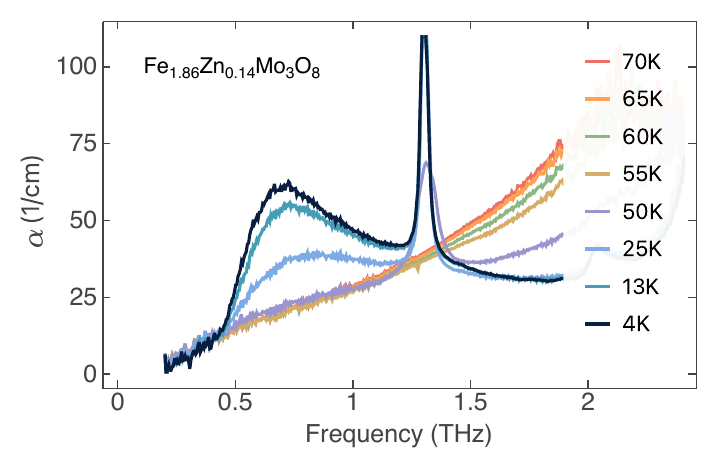}};
\node[anchor=north west,inner sep=0] (imgB) at (0,-0.265) {\includegraphics[width=0.31\textwidth]{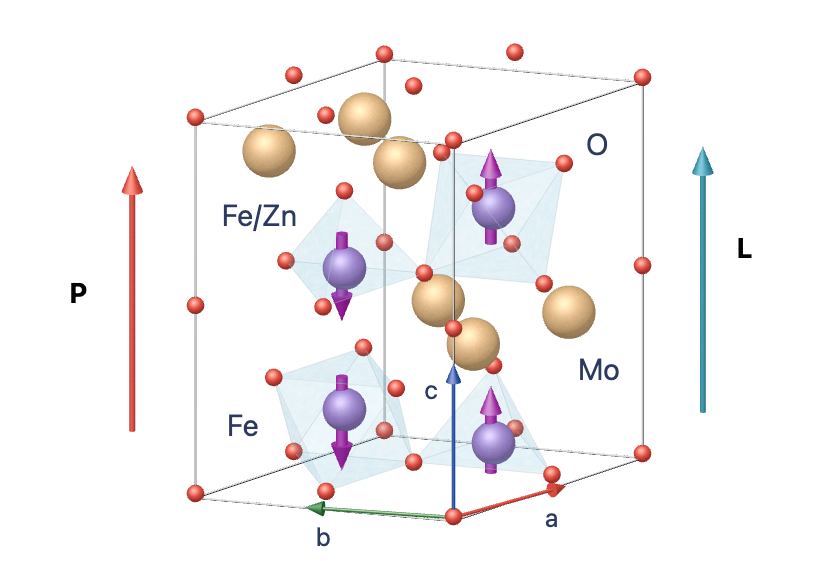}};
\node[anchor=north west,inner sep=0] (imgD) at (0.34,-0.265) {\includegraphics[width=0.31\textwidth]{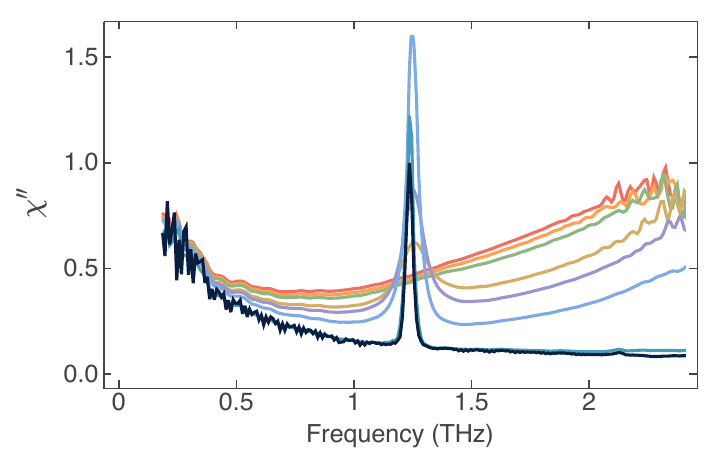}};
\node[anchor=north west,inner sep=0] (imgF) at (0.68,-0.265) {\includegraphics[width=0.31\textwidth]{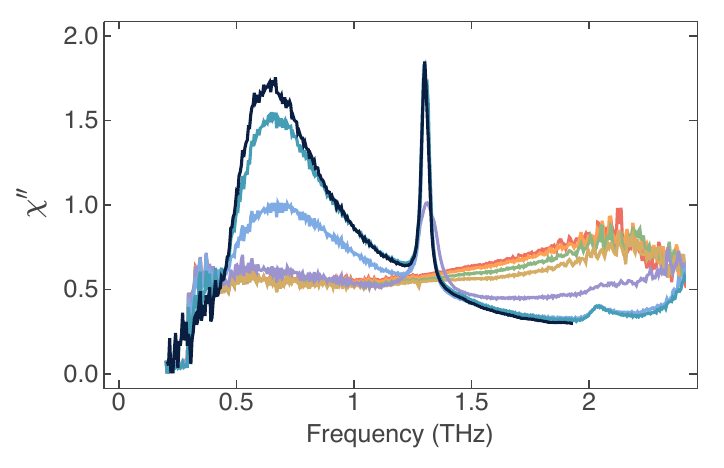}};
\foreach \nodeName/\panel in {imgA/a,imgB/b,imgC/c,imgD/d,imgE/e,imgF/f}
 {\node[anchor=south west,inner sep=0,font=\sffamily\bfseries] at ([yshift=3pt]\nodeName.north west) {\panel};}
\node[anchor=north west,inner sep=0,font=\sffamily\footnotesize] at ([xshift=38pt,yshift=-31pt]imgD.north west) {B};
\node[anchor=north west,inner sep=0,font=\sffamily\footnotesize] at ([xshift=42pt,yshift=-13pt]imgF.north west) {B};
\draw[->,line width=0.8pt,shorten >=3pt,shorten <=3pt] (imgC.south) -- (imgD.north);
\draw[->,line width=0.8pt,shorten >=3pt,shorten <=3pt] (imgE.south) -- (imgF.north);
\end{tikzpicture}
\caption{\textbf{THz response of pure and lightly Zn-doped \fmo{}:}
    (a) Illustration of our approach for a system with coupled charge,
    magnetic, and lattice degrees of freedom given by $P(t)$, $L(t)$ and
    $Q(t)$, respectively. The THz electric field $E(t)$ couples directly
    to the charge variable $P(t)$ and is measured in a THz time-domain
    experiment in transmission. The polarization dynamics is described
    by the fractional derivative $\partial^\mu P(t)/\partial t^\mu$,
    taking into account Non-Markovian processes via the coupling to a
    heat bath. (b) Crystal and magnetic structure common to pure \fmo{}
    and lightly Zn-doped \fmo{}, indicating the inherent polarization
    $P$, the
    antiferromagnetic Néel vector $L$. (c),(e) Temperature dependencies
    of the THz absorption spectra across the antiferromagnetic transition
    for pure and Zn-doped \fmo{}, respectively. (d),(f) Spectra of the
    electric loss component $\chi^{\prime\prime}$ for pure and Zn-doped
    \fmo{}, respectively.}
    \label{fig:schematic}
    \label{fig:compound}
    \label{fig:THz_pure}
    \label{fig:THz_doped}
\end{figure}

Memory effects of the electric polarization have been discussed in a large variety of dielectric materials, including gases, liquids, glasses and other solids throughout the last century
\cite{Cole:1928,Cole:1941,Jonscher:1977} and several empirical  functions such as the Cole-Cole \cite{Cole:1941}, the Cole-Davidson \cite{ColeDavidson}, or the Havriliak-Negami \cite{Havrilak} relaxation functions are used to model dielectric responses \cite{Hilfer:2002}. The phenomenological dielectric Cole-Cole (CC) relaxation function \cite{Cole:1941} can be regarded as a typical example of Non-Markovian processes involving a distribution of relaxation times \cite{Garrappa:2016}, which goes beyond the Markovian Debye relaxation with only a single relaxation time \cite{Debye:1929}. The CC response function describes the MHz and GHz responses of many dielectrics \cite{Jonscher:1977,Lunkenheimer:2003b}, while, for example, the THz response in the prototype ferroelectric material BaTiO$_3$ has been described by a Debye relaxation \cite{Hlinka_2008}. In contrast, Non-Markovian effects in magnetization dynamics only recently came into focus in connection with nonlinear optical phenomena \cite{Hartmann:2025,Hartmann:2026}, while Markovian approaches very often prove sufficient to capture spin dynamics close to thermodynamic equilibrium \cite{Glauber:1963,Ghara:2023}.  In this work, we investigate the situation, when the Non-Markovian electric polarization is coupled to the Markovian magnetization or antiferromagnetic Néel vector, for example in  multiferroic or magnetoelectric materials. Our theoretical approach allows to identify the Non-Markovian nature of the THz polarization response in Zn-doped \fmo{} (FZMO), a magnetoelectric polar antiferromagnet (see Fig.~\ref{fig:compound}) with intriguing magnetic and magneto-optical properties \cite{Csizi:2020,Ghara:2023}, providing a quantitative Non-Markovianity parameter related to the relaxation time scales governing the response. In addition, we also successfully describe the THz polarization response of materials with very different structures and physical properties such as the antiferromagnetic magnetoresistive manganite La$_{0.33}$Ca$_{0.67}$MnO$_3$ (LCMO) \cite{Gorshunov:2013} or the non-magnetic molecular crystal  \ort{} (ortho-carborane) \cite{Lunkenheimer:2006,Brighi:2022}. Gaining access to the quantitative identification of the dominant relaxation time scales in such materials,  will open a novel route to develop microscopic approaches to domain evolution processes and metamagnetic phase transitions as, for example, observed in the magnetization reversal processes of Zn doped \fmo{}~\cite{Matsuura:2023,Ghara:2023,PhysRevB.108.024421}.

\section*{Modelling the polarization response}
\addcontentsline{toc}{section}{Modelling the polarization response}
A schematic view of our theoretical and experimental approach  is illustrated in Fig.~\ref{fig:schematic}(a). Our material system is modeled by the following observables: the electric polarization $P(t)$ describing the charge degrees of freedom, the magnetic observable $L(t)$, corresponding to the magnetization for ferro- or ferrimagnets or the Néel vector for antiferromagnets, and a lattice contribution $Q(t)$. We further consider the electric field of the THz light $E(t)$ coupled to the polarization as the main drive, while the coupling of the THz magnetic field to $L(t)$ is considered negligible. Experimentally, we probe the optical response by THz time-domain spectroscopy in transmission geometry. The novelty of our approach originates from the fractional-order time derivative of the polarization, $\partial^\mu P/\partial t^\mu$, with $0<\mu\leq1$, which introduces the Non-Markovian coupling to a heat bath. This mathematical approach has been used to derive and justify many dielectric response functions used for fitting experimental results in the frequency domain, including the CC model \cite{Caputo:2014,Hilfer:2000}. Due to the integro-differential nature of the fractional derivative, the parameter $\mu$ reflects memory effects in the electric response and quantitatively describes the Non-Markovian contributions to the polarization response. The integral nature of the fractional derivative naturally takes into account subsequent effective relaxation time scales associated with, for example, different magnetic or magnetoelectric domains or phases in the material \cite{Matsuura:2023,Ghara:2023, PhysRevB.108.024421}. The main result is a generalized coupled CC-like electric susceptibility that can be used to identify Non-Markovian processes in systems with coupled charge, spin, and lattice degrees of freedom.

The coupled differential equations describing the dynamics of our system are
\begin{eqnarray}\label{eq:P}
^{C}D_t^\mu P(t) &&= -\lambda_\ast^\mu P(t) + \alpha_\ast^\mu E(t) + g_{PL} L(t) + g_{PQ} Q(t)\\
\dot L(t)  &&= g_{LL} L(t) - g_{LP} P(t) - g_{LQ} Q(t) + g_{LH}H(t) \label{eq:L}\\
\ddot Q(t)  &&+ \gamma_{\mathrm{ph}} \dot Q(t) + \omega_Q^2 Q(t)
= g_{QP} P(t) + g_{QL} L(t).\label{eq:Q}
\end{eqnarray}

Here ${}^{C}D_t^\mu$ denotes the Caputo fractional derivative of order $0<\mu\le1$ \cite{Caputo:1967} (see Supplementary Note~\ref{note:caputo} for details) and $\lambda_\ast$ and $\alpha_\ast$ denote the polarization relaxation and drive coefficients, respectively. The  coupling strengths between the dynamic variables $P(t),L(t)$ and $Q(t)$ are given by $g_{XY}$ ($X,Y=P,L,Q$). The dynamics of the magnetic order parameter $L(t)$ in Eq.~\ref{eq:L} is assumed to be governed by an overdamped Markovian relaxation with magnetic relaxation rate $g_{LL}$. Note that $L(t)$ can be regarded more generally as an overdamped bosonic degree of freedom, which could also represent the lattice in non-magnetic materials. The dynamics of the lattice variable $Q(t)$ is assumed to be governed by
a harmonic vibrational oscillator described by Eq.~\ref{eq:Q}, where $\omega_Q$ is the resonance frequency and $\gamma_{\mathrm{ph}}$ is the damping constant. This set of differential equations can be solved numerically, but here we derive the analytical electric susceptibility for the reduced model used in the fits: the external magnetic drive is neglected ($g_{LH}=0$), and direct lattice--magnetic coupling is set to zero ($g_{LQ}=g_{QL}=0$).  We proceed by solving this set of coupled equations of motion in the frequency domain after Fourier transformation and calculate the resulting polarization response $P(\omega) = \chi^e(\omega) E(\omega)$. With the Fourier convention $f(t)=\int d\omega\,e^{i\omega t}f(\omega)$, we write $\chi^e=\chi^\prime-i\chi^{\prime\prime}$ and define the positive-frequency loss component as $\chi^{\prime\prime}(\omega)\equiv-\operatorname{Im}\chi^e(\omega)$. This gives a coupled Cole--Cole (CCC)-type response function with the  loss component

\begingroup
\fontsize{8}{10}\selectfont
\begin{equation}
\chi^{\prime\prime}_{CCC}(\omega) = \frac{\alpha_\ast^\mu\bigl[\omega^\mu\sin\!\Big(\tfrac{\pi\mu}{2}\Big)
-\frac{\Gamma_L^{\mu+1}\,\omega}{g_{LL}^2 + \omega^2}  + \,\frac{\Gamma_Q^{\mu+2}\,\gamma_{\rm ph}\omega}{(\omega_Q^2 - \omega^2)^2 + (\gamma_{\rm ph}\omega)^2}\bigr]
}{
\bigl[ \lambda_\ast^\mu + \omega^\mu\cos\!\Big(\tfrac{\pi\mu}{2}\Big)
-\frac{\Gamma_L^{\mu+1}\,g_{LL}}{g_{LL}^2 + \omega^2}  -\,\frac{\Gamma_Q^{\mu+2}\,(\omega_Q^2 - \omega^2)}{(\omega_Q^2 - \omega^2)^2 + (\gamma_{\rm ph}\omega)^2} \bigr]^2 +\bigl[ \omega^\mu\sin\!\Big(\tfrac{\pi\mu}{2}\Big)
-\frac{\Gamma_L^{\mu+1}\,\omega}{g_{LL}^2 + \omega^2}  +\,\frac{\Gamma_Q^{\mu+2}\,\gamma_{\rm ph}\omega}{(\omega_Q^2 - \omega^2)^2 + (\gamma_{\rm ph}\omega)^2}\bigr]^2},
\label{eq:chi_CCC}
\end{equation}
\endgroup

which will directly be compared to experimental THz absorption spectra. The linear THz response is obtained by measuring the changes that an incident light pulse undergoes while propagating through the sample (see Fig.~\ref{fig:schematic}(a)). The changes in phase and amplitude of the pulse allow us to extract the complex refractive index and, hence, the absorption coefficient and electric susceptibility of the material.

The detailed derivation of Eq.~\ref{eq:chi_CCC} is given in Supplementary Note~\ref{note:derivation}, where we also show that we recover the original Cole-Cole model \cite{Cole:1941} by setting all coupling constants $g_{XY}$ to zero and using the parametrization $\lambda_\ast=1/\tau$ with the relaxation time $\tau$  and $\chi_0=(\alpha_\ast/\lambda_\ast)^\mu$.  Setting additionally $\mu=1$ directly leads to the standard Markovian Debye model \cite{Debye:1929} given by
\begin{equation}
\chi_D^{\prime\prime}(\omega)
= \chi_0\frac{\tau\omega}{1+(\omega\tau)^2}.
\label{eq:chi_D}
\end{equation}

As only products of the couplings of $P(t)$ to the overdamped mode $L(t)$ and the resonant mode $Q(t)$ appear in the electric susceptibility, we  introduced the  effective  parameters
$\Gamma_L^{\mu+1}=
g_{PL}g_{LP}$ and $\Gamma_Q^{\mu+2}=g_{PQ}g_{QP}$  in Eq.~\ref{eq:chi_CCC}.

\section*{Markovian and Non-Markovian THz polarization responses}
\addcontentsline{toc}{section}{Markovian and Non-Markovian THz polarization responses}

To show the applicability of our approach for magnetoelectric materials, we focus on pure and lightly Zn doped \fmo. These compounds belong to the family of polar molybdenum oxides $A_{2}$Mo$_3$O$_8$  ($A$ =  Fe, Co, Zn, Mn) \cite{Kurumaji:2015,Wang:2015,Kurumaji:2017,Tang:2019,Csizi:2020,Reschke:2022,Prodan:2022,Ghara:2023,Szaller:2025,Schilberth:2026,Schilberth:2026b}, which show a clear increase of their intrinsic polarization upon entering their respective magnetically ordered states \cite{Kurumaji:2015,Wang:2015,Tang:2019,Csizi:2020} and  exhibit various optical magnetoelectric phenomena \cite{Kurumaji:2017a,Reschke:2022,Vasin:2024}.  Pure and lightly Zn-doped \fmo{} share the crystal and magnetic structure shown in Fig.~\ref{fig:compound}(b), where the magnetic Fe ions occupy tetrahedral and octahedral lattice sites. These compounds crystallize in the hexagonal space group $P6_3mc$ and exhibit an intrinsic polarization along the crystallographic $c$-axis and a collinear antiferromagnetic state below $T_\mathrm{N}\approx 60$~K \cite{Kurumaji:2017a,Csizi:2020,Vasin:2024}. The transition into the magnetically ordered state is accompanied by an increase in the static polarization, indicating a coupling between the polarization $P$ and the magnetic order parameter $L$ \cite{Kurumaji:2015,Wang:2015,Csizi:2020}. The temperature dependences of the THz absorption spectra of pure and lightly Zn-doped \fmo{} are shown in Fig.~\ref{fig:THz_pure}(c) and (e), respectively. While pure \fmo{} (FMO) exhibits an almost temperature independent increase towards low frequencies, a broad absorption feature emerges upon magnetic ordering at about 60~K in \fzmo{} \cite{Csizi:2020}. We denote both the increase and the broad peak as  B in the following. The narrow excitation at around 1.25~THz emerges for both compounds below $T_N$ and has been identified in literature as an optical phonon which is independent of band B and will not be discussed here \cite{Csizi:2020,Wu:2023,Schilberth:2026} .

Both absorption features were found to be electric-dipole active \cite{Kurumaji:2017a,Csizi:2020,Vasin:2024} and can be attributed to the electric susceptibility response function $\chi^e$. In addition to these absorption features related to magnetic order, the spectra of both systems exhibit a strong high-frequency increase which becomes weaker upon lowering the temperature. This increase is due to an optical phonon band with an eigenfrequency of 3.6~THz observed in reflectivity measurements \cite{Reschke:2020,Csizi:2020}. In Fig.~\ref{fig:THz_pure}(d) and (f), we show the spectra of the electric loss component $\chi^{\prime\prime}$. The differences in the THz responses are evident for the two compounds. In comparison to pure \fmo{} with the temperature independent increase towards low frequencies, band B is strongly enhanced with a clear maximum at finite frequencies in \fzmo{}. For the latter, the spectral weight of band B increases in the magnetically ordered state until saturation is reached at the lowest temperatures.

\begin{figure}[!htbp]
\centering
\begin{tikzpicture}[x=\textwidth,y=\textwidth]
\node[anchor=north west,inner sep=0] (imgA) at (0,0) {\includegraphics[width=0.355\textwidth]{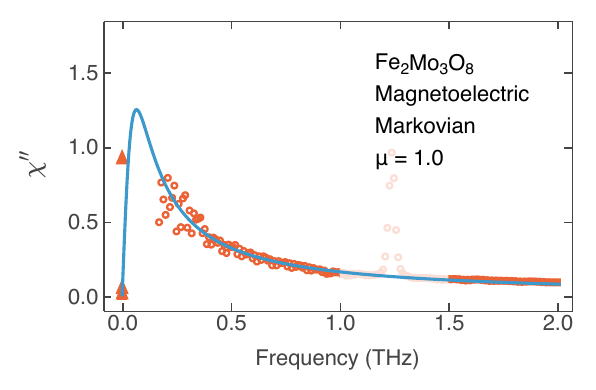}};
\node[anchor=north west,inner sep=0] (imgC) at (0.385,0) {\includegraphics[width=0.355\textwidth]{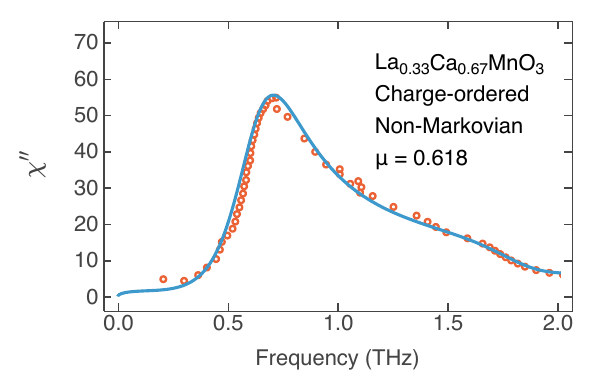}};
\node[anchor=center,inner sep=0] at (0.875,-0.115) {\includegraphics[width=0.20\textwidth]{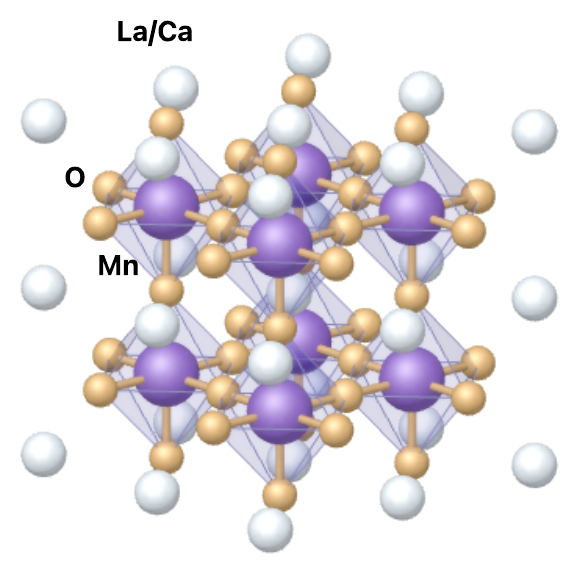}};
\node[anchor=north west,inner sep=0] (imgB) at (0,-0.285) {\includegraphics[width=0.355\textwidth]{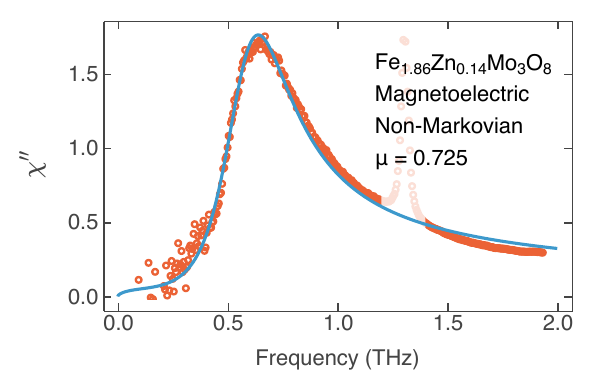}};
\node[anchor=north west,inner sep=0] (imgD) at (0.385,-0.285) {\includegraphics[width=0.355\textwidth]{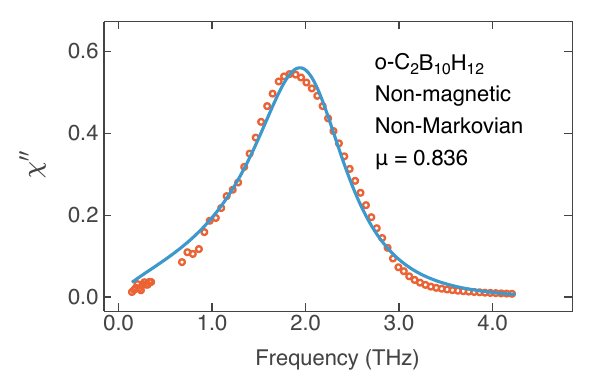}};
\node[anchor=center,inner sep=0] at (0.875,-0.400) {\includegraphics[width=0.20\textwidth]{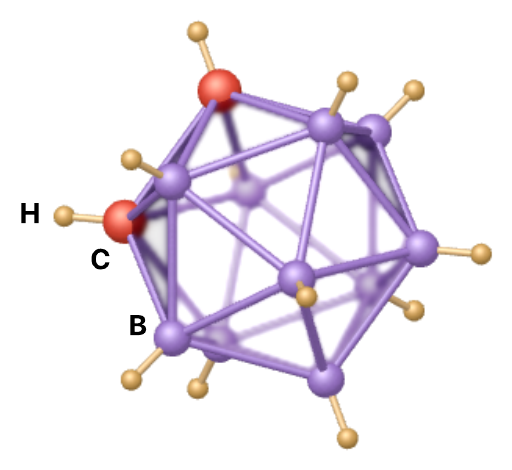}};
\foreach \nodeName/\panel in {imgA/a,imgB/b,imgC/c,imgD/d}
 {\node[anchor=south west,inner sep=0,font=\sffamily\bfseries] at ([yshift=3pt]\nodeName.north west) {\panel};}
\end{tikzpicture}
\caption{\textbf{THz polarization response of different materials:} Frequency-dependent electric loss
    $\chi^{\prime\prime}(\omega)$ of (a) \fmo{} in the AFM phase at $4~\mathrm{K}$  (open circles), solid triangles correspond to low-frequency dielectric data, and of
    (b) \fzmo{} in the AFM phase at $4~\mathrm{K}$, of (c) the colossal magnetoresistance manganite La$_{0.33}$Ca$_{0.67}$MnO$_3$ (data obtained from
    ref.~\cite{Gorshunov:2013}), and of (d) the molecular material ortho-carborane, \ort, measured at $199~\mathrm{K}$ (data obtained from ref.~\cite{Lunkenheimer:2006}). The distorted perovskite structure of \lcmo{} and the molecular unit of \ort{} are shown on the right-hand sides of panels (c) and (d). Solid lines are fits using $\chi^{\prime\prime}_{\mathrm{CCC}}$ in Eq.~\ref{eq:chi_CCC}, revealing a Markovian Debye relaxation for \fmo{} and Non-Markovian contributions for the other materials. The narrow excitation at around 1.25~THz in panels (a) and (b) is independent of band B and is excluded from the fitting.
    }
    \label{fig:chi_fits}
\end{figure}

This distinctly different behavior of  band B in the two compounds will serve as a showcase, how Non-Markovian fingerprints in the polarization response can be detected and quantified by applying $\chi^{\prime\prime}_{CCC}(\omega)$ to the THz response:
For pure \fmo{} the low-frequency cutoff of our THz data only signals an increase towards lowest temperatures of band B (Fig.~\ref{fig:chi_fits}(a)). Therefore, additional dielectric measurements down to 1\,Hz (triangles in Fig.~\ref{fig:chi_fits}(a)) were performed. Using both datasets, we restrict our model to the minimal parameter set without any couplings to $L(t)$ and $Q(t)$, namely the Markovian Debye model given by Eq.~\ref{eq:chi_D} and characterized by $\mu=1$ and find a good agreement with the experimental data as shown in Fig.~\ref{fig:chi_fits}(a). The situation changes entirely, when analyzing band B in \fzmo{}. In this case, we can still restrict the model by neglecting the coupling $g_{PQ}$ to the lattice mode, but it requires a finite coupling to the underdamped bosonic degree of freedom described by $L(t)$ and a clearly Non-Markovian parameter $\mu=0.725$. A direct comparison of the extracted parameters for \fmo{} and \fzmo{} is given in Table~\ref{tab:ccc_fit_params}. The drive coefficient $\alpha_\ast$ is of the same order of magnitude for the two systems, which reflects the overall similar static magnetic and electric polarization properties of the two compounds. However, the relaxation rate $\lambda_\ast$ differs clearly by three orders of magnitude revealing the difference of the polarization dynamics in the case of single relaxational time scale in the Debye model versus a distribution of time scales incorporated in the Non-Markovian approach. To check the robustness of the Non-Markovian parameter $\mu$, we investigated its reliability by fitting the electric susceptibility of \fzmo{} with the parameter $\mu$ fixed at different values, which confirmed the obtained value $\mu=0.725$ as the optimal parameter for \fzmo{} (see Supplementary Fig.~\ref{fig:profile} for details). Before discussing the possible origin of this distinctly different behavior, we want to point out that the overall shape of band B in \fzmo{} and the typical energy scale in the meV range is reminiscent of what is well-known for a long time as 'boson peak' in many glass-forming materials, which can be regarded as paradigms of disordered systems \cite{Chumakov:2004,Lunkenheimer:2003, Lunkenheimer:2006,Mori:2020,Tomterud:2023}. Many phenomenological and microscopic theories have been presented over the decades in relation to the boson peak, all of them naturally involving a coupling to bosonic degrees of freedom of the materials. Our phenomenological approach does not invalidate these theories, but offers a new route to evaluate the importance of Non-Markovian processes for materials with such a THz response as we will show in the following.

To show the applicability of our approach to very different classes of materials with reported boson peaks, we analyzed the reported peaks in polycrystalline  La$_{0.33}$Ca$_{0.67}$MnO$_3$~\cite{Gorshunov:2013}, a charge-ordered and antiferromagnetic member of the well-known colossal magnetoresistance manganites \cite{Ramirez:1997,Imada:1998,Salamon:2001} with a distorted perovskite structure (see Fig.~\ref{fig:chi_fits}(c) right-hand side), and in the nonmagnetic material \ort{} called ortho-carborane, where the molecular units (see Fig.~\ref{fig:chi_fits}(d) right-hand side) form plastic crystals with characteristic glassy dynamics \cite{Lunkenheimer:2006}. For ortho-carborane we directly used
the reported data for $\chi^{\prime\prime}$ at 199~K \cite{Lunkenheimer:2006} in its close-packed cubic configuration of rotating molecules (space group $Pa\bar{3}$) \cite{Brighi:2022}, while for La$_{0.33}$Ca$_{0.67}$MnO$_3$ we obtained the electric susceptibility after subtracting a high-energy increase of the reported optical conductivity using a parabolic frequency dependence assigned to an optical phonon as suggested in the original study \cite{Gorshunov:2013}. The experimental data for both compounds and the corresponding fitting curves using Eq.~\ref{eq:chi_CCC} are shown in Fig.~\ref{fig:chi_fits}(c) and (d). They reveal two more distinct parameter regimes of our model as listed in Table~\ref{tab:ccc_fit_params}. The reported boson-peak of  ortho-carborane can be described by $\chi^{\prime\prime}_{CCC}(\omega)$ with $\mu=0.836$ and a coupling to the overdamped bosonic variable $L(t)$, which must represent the lattice degrees of freedom in this non-magnetic material. Moreover, the relaxation and coupling parameters are much larger than for the magnetic compounds, underlining that the physical processes at work are very different. For the charge- and antiferromagnetically ordered material La$_{0.33}$Ca$_{0.67}$MnO$_3$, both the coupling to the magnetic order parameter $L(t)$ and to the lattice variable $Q(t)$ represented by the parameters $\Gamma_L$ and $\Gamma_Q$, respectively, need to be finite. The necessity to include $\Gamma_Q\neq 0$ for LCMO arises due to the shoulder at about 1.6~THz, which reportedly emerges below the CO transition at about 240~K, while the main broad-peak feature at about 0.7~THz appears around the antiferromagnetic transition below  120~K \cite{Gorshunov:2013}. We therefore attribute the occurrence of the Non-Markovian THz response to the coupling of $P(t)$ to the antiferromagnetic order parameter $L(t)$ in \lcmo{} and \fzmo.

\begin{table}[!htbp]
\caption{\textbf{Fitted susceptibility parameters.} Parameters obtained by fitting the experimental electric susceptibilities for the magnetoelectric polar antiferromagnets (AFM) \fmo{} (FMO) and \fzmo{} (FZMO), and for the charge-ordered (CO) AFM La$_{0.33}$Ca$_{0.67}$MnO$_3$ (LCMO), and the non-magnetic molecular material ortho-carborane \ort{} using Eq.~\ref{eq:chi_CCC}. All parameter values  are given in THz except for the dimensionless Non-Markovianity parameter $\mu$.}
\label{tab:ccc_fit_params}
\centering
\begingroup
\footnotesize
\setlength{\tabcolsep}{3pt}
\renewcommand{\arraystretch}{1.2}
\begin{tabular}{lccccccccc}
\hline
  & $\mu$ & $\alpha_\ast$ & $\lambda_\ast$
 & $\Gamma_L$ & $g_{LL}$ & $\Gamma_Q$ & $\omega_Q$ & $\gamma_{\mathrm{ph}}$ & properties\\
\hline
FMO
 & 1.00 & 0.165 &  $6.61\times10^{-2}$ &   0 & 0 & 0 & 0 & 0 & polar, AFM\\
FZMO
 & 0.725 & 0.394 & $5.88\times10^{-5}$ &  0.671 & 0.630 & 0 & 0 & 0 & polar, AFM\\
LCMO
 & 0.618 & 99.8 & $1.07\times10^{-6}$ &  0.643 & 0.589 & 0.866 & 1.92 & 0.340 & CO, AFM\\
\ort
 & 0.836 &  $6.71\times10^{-2}$ & 34.84 & 30.02 & 25.78 & 0 & 0 & 0 & non-magnetic \\
\hline
\end{tabular}
\endgroup
\end{table}

\section*{Discussion and outlook}
\addcontentsline{toc}{section}{Discussion and outlook}
While it is clear that the investigated materials with a Non-Markovian $\mu\neq 1$ do exhibit very different microscopic physics, all three compounds share the inherent presence of disorder: As a molecular plastic crystal ortho-carborane possesses clearly structural disorder due to rotational degrees of freedom \cite{Brighi:2022}, which may account for the underlying overdamped bosonic coupling to $L(t)$. Moreover, additional relaxation processes are at work at lower frequencies as in all glass-forming materials \cite{Lunkenheimer:2003}. Instead, in the antiferromagnets \lcmo{} and \fzmo{} disorder appears in two different channels: Structural disorder is inherent due to the substitution of La by Ca and Fe by Zn on specific lattice sites, which like all lattice defects break the symmetry of the underlying crystallographic symmetry. Moreover, there will be disorder in the magnetic degrees of freedom. In \fzmo{} the isovalent non-magnetic Zn$^{2+}$ ions directly dilute the antiferromagnetic Fe$^{2+}$ sublattices \cite{Varret:1972,Bertrand:1975,Ji:2022}, while in \lcmo{} the substitution of La$^{3+}$ by Ca$^{2+}$ leads to a mixed valence Mn$^{3+}$/Mn$^{4+}$ magnetic lattice and a competition of superexchange and double-exchange interactions \cite{Salamon:2001}. While the doping concentrations and the accompanying structural disorder are very different in the two materials, we find that the polarization response of these two antiferromagnets requires similar coupling parameters $\Gamma_L$ and $g_{LL}$ for the magnetic order parameter $L(t)$. The relaxation parameter $\lambda_\ast$ is larger in FZMO than in LCMO (Table~\ref{tab:ccc_fit_params}).

The similarity between these effects, and the emergence of Non-Markovian THz signatures only upon the development of long-range magnetic order, suggest that the collective spin dynamics inherit an effective memory of the underlying doping-induced disorder \cite{Hartmann:2025,Hartmann:2026}, even though the individual spin dynamics are conventionally described within a memoryless Markovian framework~\cite{Ghara:2023}.

\begin{figure}[!htbp]
    \centering
    \begin{tikzpicture}[x=0.55\linewidth,y=-0.55\linewidth]
        \node[anchor=north west,inner sep=0,outer sep=0] at (0,0.06863)
            {\includegraphics[width=0.55\linewidth,trim=0 82bp 0 56bp,clip]{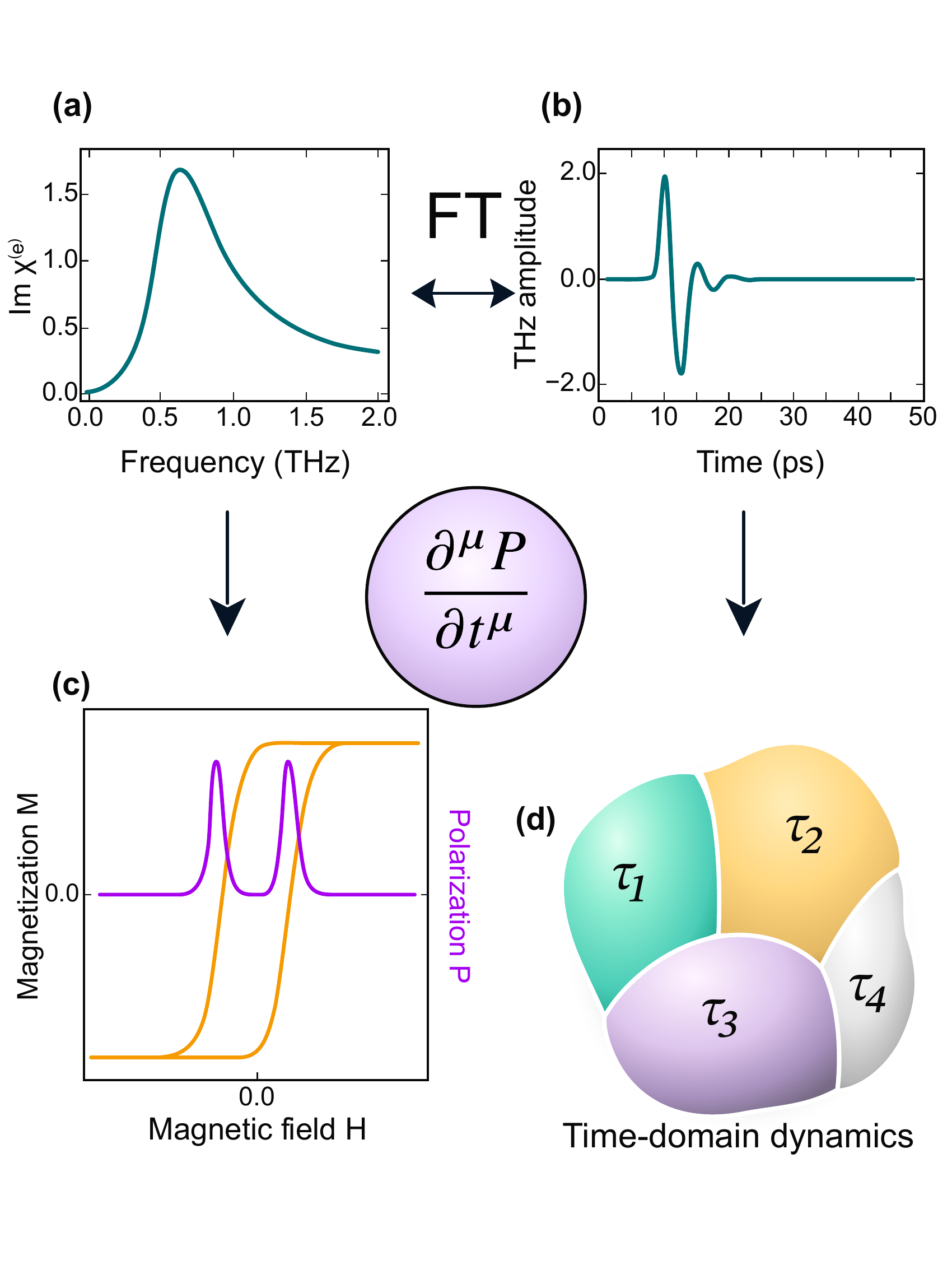}};
        \fill[white] (0.420,0.185) rectangle (0.533,0.328);
        \fill[white] (0.527,0.297) rectangle (0.544,0.315);
        \node[font=\sffamily\fontsize{13}{15}\selectfont,inner sep=0] at (0.474,0.241) {FT};
        \draw[<->,>=latex,line width=0.85pt] (0.434,0.306) -- (0.514,0.306);
        \foreach \x/\y in {0.048/0.085,0.561/0.085,0.047/0.692,0.535/0.833}
            \fill[white] (\x,\y) rectangle ++(0.060,0.050);
        \foreach \x/\y/\letter in {
            0.055/0.090/a,0.568/0.090/b,
            0.055/0.691/c,0.568/0.754/d}
            \node[anchor=north west,inner sep=0,font=\sffamily\bfseries,
                  text height=1.5ex,text depth=0pt] at (\x,\y) {\letter};
    \end{tikzpicture}
    \caption{\textbf{Schematic illustration of Non-Markovian dynamical response and coupled ferroic properties.}
    (a) Frequency-dependent imaginary part of the electric susceptibility obtained by Fourier transformation (FT) from (b) the corresponding time-domain THz amplitude response, both bearing signatures of Non-Markovianity with $\mu\neq 1$.
    (c) Schematic polarization and magnetization response of Zn doped \fmo{}~\cite{Ghara:2023}.
    (d) Illustration of coexistence and dynamics of  ferroic domains whose collective evolution may reflect the Non-Markovian character of the system.}
    \label{fig:outlook}
\end{figure}

Non-Markovian THz contributions are not only present in the electric susceptibility as considered here via $\chi^{e}_{CCC}(\omega)$. The numerical framework can be extended to more complex scenarios (see Supplementary Note~\ref{note:caputo}), including the presence of static or time-dependent external magnetic fields, thereby enabling the calculation of the corresponding linear magnetic and magnetoelectric response functions, which may also exhibit signatures of Non-Markovian dynamics.

This opens a new route for identifying Non-Markovian effects in very challenging scenarios like the observed time- and disorder dependent domain dynamics in Zn doped \fmo{} \cite{Matsuura:2023,Ghara:2023}. The identification of $\mu$ via the polarization response in the frequency domain represents an important milestone for this approach. The general road map towards Non-Markovian magnetization dynamics is illustrated in Fig.~\ref{fig:outlook}. The central point is the identification of the Non-Markovianity of the THz polarization response via the fractional time derivative and the coupling to magnetic and lattice degrees of freedom as illustrated in Fig.~\ref{fig:outlook} (a) and (b), which was achieved in this study. The next step for the future will be to access the broad distribution of switching times, which can be associated with different mechanisms such as pinning energies, local environments, and domain-wall mobilities in the usually mesoscopic domains of polar, ferroelectric and magnetic materials, schematically depicted in Fig.~\ref{fig:outlook}(d). In particular, the coupling of polarization and magnetization in the unusual magnetization reversal  \cite{Ghara:2023} schematically shown in Fig.~\ref{fig:outlook}(c) and  the reported domain growth dynamics \cite{Matsuura:2023} in Zn doped \fmo{} can serve as a role model for other magnetoelectric or multiferroic systems.

\section*{Methods}
\addcontentsline{toc}{section}{Methods}

\subsection*{Crystal growth and spectroscopy}

Single crystals of \fmo{} and \fzmo{} were grown by the chemical-transport-reaction method in a temperature gradient between 950 and 900$\,^{\circ}$C, using TeCl$_4$ as the transport agent; further growth details are given in refs.~\cite{Reschke:2020,Csizi:2020}. X-ray diffraction confirmed a single-phase composition with hexagonal $P6_3mc$ symmetry.

Temperature-dependent time-domain THz spectroscopy was performed on plane-parallel, $ab$-plane single crystals of \fmo{} and \fzmo{}. A TOPTICA TeraFlash time-domain THz spectrometer combined with a flow-type cryostat enabled measurements down to 4~K. From the complex transmission, we extracted the complex refractive index $\tilde n(\omega)$ using the standard transmission analysis. Assuming a negligible magnetic response in the THz range, the complex electric susceptibility was calculated as $\chi(\omega)=\tilde n^2(\omega)-1$.

Low-frequency dielectric measurements were performed in a helium-flow cryostat (Oxford Instruments) using a high-impedance frequency-response analyzer (Novocontrol Alpha Analyzer).

\subsection*{Data availability}
All data underlying this study, including the measured frequency-dependent refractive-index $n(\omega)$ and extinction-coefficient $k(\omega)$ data, the electric-loss spectra $\chi^{\prime\prime}(\omega)$, and the fitted curves, have been deposited in the Zenodo dataset~\cite{Vasin:2026Dataset}. The crystals can be synthesized using the growth procedure described above and the references cited therein.

\section*{Acknowledgements}
\addcontentsline{toc}{section}{Acknowledgements}

We want to thank M.~Dressel, A.~Loidl and P.~Lunkenheimer for stimulating discussions. Moreover, we are grateful that P.~Lunkenheimer provided the experimental data for ortho-carborane from \cite{Lunkenheimer:2006}.
\section*{Funding}
\addcontentsline{toc}{section}{Funding}
Financial support by the Deutsche Forschungsgemeinschaft (DFG, German Research Foundation) – TRR 360, project no. 492547816 is gratefully acknowledged.
\section*{Author contributions}
\addcontentsline{toc}{section}{Author contributions}
K.V. measured the THz transmission spectra and evaluated them together with V.R., S.A. and L.C.; L.P. synthesized and characterized the crystals; S.G. performed low-frequency dielectric measurements.  L.C. developed the theoretical model; K.V., J.D., and L.C. wrote the manuscript. All authors contributed to the discussion and interpretation of the experimental and theoretical results and to the completion of the study.
\section*{Competing interests}
\addcontentsline{toc}{section}{Competing interests}
The authors declare no competing interests.

\printbibliography[heading=bibintoc,title={References}]

\clearpage
\section*{Supplementary Information}
\addcontentsline{toc}{section}{Supplementary Information}
\setcounter{figure}{0}
\renewcommand{\thefigure}{S\arabic{figure}}
\renewcommand{\theHfigure}{supp.\arabic{figure}}
\setcounter{equation}{0}
\renewcommand{\theequation}{S\arabic{equation}}
\renewcommand{\theHequation}{supp.\arabic{equation}}
\newcounter{suppnote}
\newcommand{\suppnote}[2]{\clearpage\refstepcounter{suppnote}\label{#1}%
  \subsubsection*{Supplementary Note \thesuppnote. #2}%
  \addcontentsline{toc}{subsubsection}{Supplementary Note \thesuppnote. #2}}

\subsection*{Materials and Methods}
\addcontentsline{toc}{subsection}{Materials and Methods}

\subsubsection*{Fitting procedure}
\addcontentsline{toc}{subsubsection}{Fitting procedure}
The generalized susceptibility is fitted by bounded nonlinear least squares. We optimize $\alpha_\ast$, $\lambda_\ast$, $\mu$, $\Gamma_L$, $g_{LL}$, $\Gamma_Q$, $\omega_Q$ and $\gamma_{\mathrm{ph}}$ (if needed) using bounded Nelder--Mead optimization. Each active parameter is constrained to vary by $\pm25\%$ around its initial value.

The objective function is the sum of squared residuals,
\begin{equation}
\sum_i\left[\chi''_{\mathrm{model}}(\omega_i)-\chi''_{\mathrm{exp}}(\omega_i)\right]^2,
\end{equation}
with the parameter bounds imposed during the optimization.

\begin{figure}[!htbp]
\centering
\includegraphics[width=0.346988\textwidth]{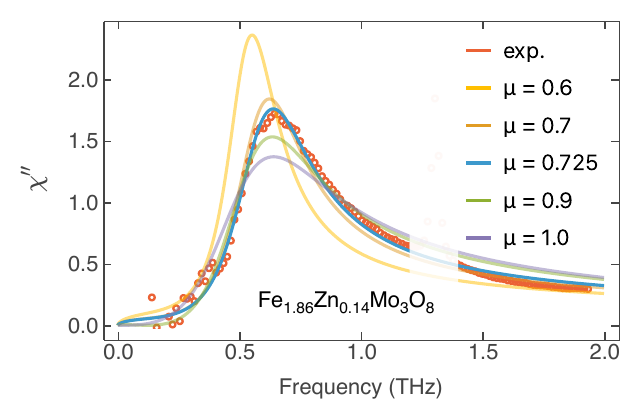}
\caption{\textbf{Profile-fit sensitivity of the generalized Cole--Cole susceptibility to the fractional exponent $\mu$ for \fzmo{} in the AFM state at $4~\mathrm{K}$.} For each curve, $\mu$ is fixed at a trial value while the remaining active no-$Q$ fit parameters are reoptimized. The resulting change in line shape shows that $\mu$ is constrained independently of the other model parameters.}
\label{fig:profile}
\addcontentsline{toc}{subsubsection}{Figure S1. Sensitivity to the fractional exponent}
\end{figure}

To assess whether the fractional exponent $\mu$ is independently constrained by the data, we perform a profile-fit sensitivity analysis for \fzmo{} at $4~\mathrm{K}$. In this procedure, $\mu$ is fixed to a series of trial values and the remaining active no-$Q$ parameters ($\alpha_\ast$, $\lambda_\ast$, $\Gamma_L$, and $g_{LL}$) are reoptimized within the same bounds used for the main fit. Supplementary Fig.~\ref{fig:profile}  shows the resulting $\chi_{\mathrm{CCC}}^{\prime\prime}(\omega)$ curves. Although the other parameters can partly compensate changes in the overall amplitude and relaxation scale, changing $\mu$ alters the simultaneous description of the low-frequency background and the finite-frequency bosonic feature. The sensitivity of the line shape to $\mu$ therefore demonstrates that the Non-Markovian exponent is identifiable from the measured spectrum and is not merely redundant with the coupling parameters.

\subsection*{Supplementary Text}
\addcontentsline{toc}{subsection}{Supplementary Text}

Only products of forward and backward coupling coefficients enter the fitted electric susceptibility. In systems in thermal equilibrium with dynamics described by a Hermitian Hamiltonian or free energy, Onsager reciprocity relations are obeyed and consequently $g_{XY}=g_{YX}$. If time-reversal symmetry is broken, the system is driven or it is in non-equilibrium, one should in general assume $g_{XY}\ne g_{YX}$. Fractional dynamics and memory effects may under some conditions allow asymmetric coupling coefficients.

The analytical susceptibility was evaluated directly for the reported fits. Supplementary Note~\ref{note:caputo} describes a possible time-domain extension combining the fractional predictor--corrector method~\cite{di.fo.02} with Runge--Kutta integration; Supplementary Note~\ref{note:derivation} derives the frequency-domain susceptibility.

\suppnote{note:caputo}{The Caputo fractional derivative and its self-consistent numerical integration}

The system of the equations
\begin{eqnarray}\label{sm:eq:P}
&&^{C}D_t^\mu P(t) = -\lambda_\ast^\mu P(t) + \alpha_\ast^\mu E(t) + g_{PL} L(t) + g_{PQ} Q(t)\\
&&\dot L(t)  = g_{LL} L(t) - g_{LP} P(t) - g_{LQ} Q(t) + g_{LH}H(t) \label{sm:eq:L}\\
&&\ddot Q(t)  + \gamma_{\mathrm{ph}} \dot Q(t) + \omega_Q^2 Q(t)
= g_{QP} P(t) + g_{QL} L(t).\label{sm:eq:Q}
\end{eqnarray}
is fully mutually coupled. It relates one fractional–order equation for the polarization $P(t)$, to a set of standard ordinary differential equations: one of first-order for the magnetic order parameter $L(t)$ and one of second order for the phonon mode modeled as a damped harmonic oscillator with an optical phonon displacement $Q(t)$ with velocity $V(t)=\dot Q(t)$.
The polarization follows a fractional dynamical equation with a Caputo
time derivative of order $0<\mu<1$ given by
\begin{equation}
{}^{C}D_t^\mu u(t) = \frac{1}{\Gamma(1-\mu)}
\int_0^t \frac{u'(s)}{(t-s)^\mu} \, ds ,
\end{equation}
where $u(t)$ is a sufficiently smooth function, a property which is usually the case for the electric polarization. This formulation has two important aspects: it involves the classical derivative $u'(s)$, allowing standard initial conditions, and it constitutes a convolution with a weakly singular kernel $(t-s)^{-\mu}$, introducing a long-time memory effect. For $\mu=1$, the Caputo derivative reduces to the ordinary first derivative.

In the following section, we present an analytical solution for the electric susceptibility in the frequency domain. The fits reported here evaluate that analytical susceptibility directly. The coupled equations can also be solved numerically, providing the full time series $P(t)$. For such a numerical solution, a direct Fourier transformation of the time-windowed polarization and applied field gives $\chi(\omega)=P(\omega)/E(\omega)$.

A mixed scheme can be used as a recipe for this numerical extension. The polarization $P(t)$ (fractional order) can be evolved using the predictor--corrector method of Diethelm, also known as the PECE scheme. The magnetic and phonon modes $(L,Q,V)$ can be integrated with a classical fourth-order Runge--Kutta (RK4) method over each time step. Coupling is handled self-consistently: the RK4 stages use the \emph{predicted} polarization $P^{\mathrm{pred}}$, interpolated between its values at $t_n$ and $t_{n+1}$, to form predicted values $L^{\mathrm{pred}},Q^{\mathrm{pred}},V^{\mathrm{pred}}$, which are then used in the Diethelm \emph{corrector} step~\cite{di.fo.02}. A final RK4 step using the corrected $P(t)$ updates $(L,Q,V)$; the correction can be repeated if closer convergence of the coupled endpoint values is required.

Technically, the scheme involves a temporal discretization on a uniform time interval $t_n=n\Delta t$, $n=0,1,\dots,N$. Writing the right-hand side of Eq.~\eqref{sm:eq:P} as $F_P(t)$, the Caputo equation is equivalently expressed as
\begin{equation}
P(t)=P(0)+\frac{1}{\Gamma(\mu)}\int_0^t(t-s)^{\mu-1}F_P(s)\,ds.
\end{equation}
The predictor--corrector method replaces this fractional integral with weighted sums over past time steps. In the predictor, the coefficients are
\begin{equation}
b_k=(k+1)^\mu-k^\mu,
\end{equation}
giving
\begin{equation}
P_{n+1}^{\mathrm{pred}}=P_0+\frac{\Delta t^\mu}{\Gamma(\mu+1)}
\sum_{j=0}^{n}b_{n-j}F_P(t_j),\qquad P_0=P(0).
\end{equation}
For the Adams--Moulton corrector, the interior coefficients are
\begin{equation}
a_k=(k+2)^{\mu+1}-2(k+1)^{\mu+1}+k^{\mu+1}.
\end{equation}
The initial-point coefficient is $a_{0,n+1}=n^{\mu+1}-(n-\mu)(n+1)^\mu$, and the new-point coefficient is unity. Thus the corrected polarization is

\begin{equation}
P_{n+1}=P_0+\frac{\Delta t^\mu}{\Gamma(\mu+2)}
\left[F_P^{\mathrm{pred}}(t_{n+1})+a_{0,n+1}F_P(t_0)
+\sum_{j=1}^{n}a_{n-j}F_P(t_j)\right],
\end{equation}

where $F_P^{\mathrm{pred}}(t_{n+1})$ uses the predicted coupled variables. These coefficients encode the memory effect characteristic of fractional derivatives.

\suppnote{note:derivation}{Derivation of the coupled Cole-Cole susceptibility \texorpdfstring{$\chi^{\prime\prime}_{CCC}(\omega)$}{(CCC)}} \label{sm:app:derivationofchi}

In this subsection we use the Green's function form of the coupled differential equations~\eqref{sm:eq:P}-\eqref{sm:eq:Q} to derive an analytic form of the electric susceptibility.
Working with Fourier convention $f(t)=\int d\omega \, e^{i\omega t} f(\omega)$,  equations~\eqref{sm:eq:P}-\eqref{sm:eq:Q} can be solved in frequency space
using a matrix form, defining the field vector
$\boldsymbol{\Phi}(\omega) = \begin{pmatrix} P \\ Q \\ L \end{pmatrix}$. We write the coupled system as
\begin{equation}
\boldsymbol{D}^{-1}(\omega) \boldsymbol{\Phi}(\omega) = \begin{pmatrix} \alpha_\ast^\mu E(\omega) \\ 0 \\ -g_{LH} H(\omega) \end{pmatrix}
\end{equation}
with the external frequency dependent THz electric and magnetic fields $E(\omega)$ and $H(\omega)$, respectively, and the inverse Green's function matrix $\boldsymbol{D}^{-1}(\omega)$, which in the case of negligible effects of the magnetic field, i.e. $g_{LH}=0$, is given by

\begin{equation}\label{sm:eq:D}
\boldsymbol{D}^{-1}(\omega) =
\begin{pmatrix}
D_P(\omega) & -g_{PQ} & -g_{PL} \\
-g_{QP} & D_Q(\omega) & -g_{QL} \\
-g_{LP} & -g_{LQ} & D_L(\omega)
\end{pmatrix}.
\end{equation}

Here, $D_P(\omega)= \lambda_\ast^\mu +(i\omega)^\mu$, $D_{Q}(\omega) = \omega_{Q}^2 - \omega^2 + i\gamma_{\mathrm{ph}}\omega $ and $D_L(\omega) = g_{LL} - i \omega$.
The full Green's function is defined by inverting Eq.\eqref{sm:eq:D} and all susceptibilities are matrix elements related to the full retarded Green’s function:
\begin{equation}
\boldsymbol{\chi}(\omega) \propto  \boldsymbol{G}(\omega) = [\boldsymbol{D}^{-1}(\omega)]^{-1}.
\end{equation}
For the reduced model used to obtain Eq.~\eqref{sm:eq:chi_CCC}, we set the direct lattice--magnetic couplings $g_{LQ}$ and $g_{QL}$ to zero. The bare inverse propagator for the polarization mode is
$D_P(\omega)= \lambda_\ast^\mu + (i\omega)^{\mu}$, with $0<\mu<1$, which is responsible for the background Cole--Cole susceptibility:
\begin{equation}
\chi^{PP}_{CC}(\omega)
= \frac{\alpha_\ast^\mu}{D_P(\omega)}
= \frac{\alpha_\ast^\mu}{\lambda_\ast^\mu + (i\omega)^{\mu}} .
\end{equation}
to which the magnetic $\Sigma_L(\omega)$ and phonon mode-$\Sigma_{\mathrm{ph}}(\omega)$ self-energies given by
\begin{align}
\Sigma_L(\omega)
&= \frac{\Gamma_L^{\mu+1}}{g_{LL} - i\omega} \\
\Sigma_{\mathrm{ph}}(\omega)
&=
\frac{\Gamma_Q^{\mu+2}}{\omega_Q^2 - \omega^2 + i\gamma_{\mathrm{ph}} \omega}
\end{align}
are added. These self-energies were obtained by integrating out the overdamped magnetic variable $L$  and the harmonic phonon variable $Q$ with frequency $\omega_Q$ and damping $\gamma_{\mathrm{ph}}$.  Moreover, we introduced the products of the  coupling constants
\begin{equation}
\Gamma_L^{\mu+1} \equiv  g_{PL}g_{LP},\qquad
\Gamma_Q^{\mu+2} \equiv g_{PQ}g_{QP},
\label{sm:eq:effective_scales}
\end{equation}
which will effectively appear in the electric susceptibility as fitting parameters.

The Dyson-resummed susceptibility is then given by a coupled-Cole-Cole (CCC) susceptibility
\begin{equation}\label{sm:eq:chi_full}
\chi_{\mathrm{CCC}}(\omega)
= \frac{\alpha_\ast^\mu}{
\lambda_\ast^\mu + (i\omega)^{\mu}
- \Sigma_L(\omega)
- \Sigma_{\mathrm{ph}}(\omega)
}.
\end{equation}
We define the Dyson denominator of the full susceptibility as
$D(\omega)=\lambda_\ast^\mu + (i\omega)^\mu - \Sigma(\omega)$, with  the total self-energy $\Sigma(\omega) = \Sigma_L(\omega)
+ \Sigma_{\mathrm{ph}}(\omega)$.
The real part of the Dyson denominator is then obtained as
\begin{align}
\Re D(\omega) &= \lambda_\ast^\mu + \omega^\mu\cos\Big(\frac{\pi\mu}{2}\Big) - \Re\Sigma(\omega), \\
\Re\Sigma(\omega) &= \frac{\Gamma_L^{\mu+1}\,g_{LL}}{g_{LL}^2 + \omega^2} +\frac{\Gamma_Q^{\mu+2}\,(\omega_Q^2 - \omega^2)}{(\omega_Q^2 -\omega^2)^2 + (\gamma_{\rm ph}\omega)^2}, \nonumber
\end{align}
and the imaginary part reads as follows:
\begin{align}
\Im D(\omega) &= \omega^\mu\sin\Big(\frac{\pi\mu}{2}\Big) - \Im\Sigma(\omega), \\
\Im\Sigma(\omega) &= \frac{\Gamma_L^{\mu+1}\,\omega}{g_{LL}^2 + \omega^2}  -\,\frac{\Gamma_Q^{\mu+2}\,\gamma_{\rm ph}\omega}{(\omega_Q^2 - \omega^2)^2 + (\gamma_{\rm ph}\omega)^2}
\label{sm:eq:D_parts}
\end{align}
For the stated $e^{i\omega t}$ convention, we write $\chi_{\mathrm{CCC}}=\chi^\prime_{\mathrm{CCC}}-i\chi^{\prime\prime}_{\mathrm{CCC}}$ and define the positive-frequency loss component as $\chi^{\prime\prime}(\omega)\equiv-\operatorname{Im}\chi_{\mathrm{CCC}}(\omega)$. It is given by

\begingroup
\fontsize{8}{10}\selectfont
\begin{equation}
\chi^{\prime\prime}_{CCC}(\omega) = \frac{\alpha_\ast^\mu\bigl[\omega^\mu\sin\!\Big(\tfrac{\pi\mu}{2}\Big)
-\frac{\Gamma_L^{\mu+1}\,\omega}{g_{LL}^2 + \omega^2}  + \,\frac{\Gamma_Q^{\mu+2}\,\gamma_{\rm ph}\omega}{(\omega_Q^2 - \omega^2)^2 + (\gamma_{\rm ph}\omega)^2}\bigr]
}{
\bigl[ \lambda_\ast^\mu + \omega^\mu\cos\!\Big(\tfrac{\pi\mu}{2}\Big)
-\frac{\Gamma_L^{\mu+1}\,g_{LL}}{g_{LL}^2 + \omega^2}  -\,\frac{\Gamma_Q^{\mu+2}\,(\omega_Q^2 - \omega^2)}{(\omega_Q^2 - \omega^2)^2 + (\gamma_{\rm ph}\omega)^2} \bigr]^2 +\bigl[ \omega^\mu\sin\!\Big(\tfrac{\pi\mu}{2}\Big)
-\frac{\Gamma_L^{\mu+1}\,\omega}{g_{LL}^2 + \omega^2}  +\,\frac{\Gamma_Q^{\mu+2}\,\gamma_{\rm ph}\omega}{(\omega_Q^2 - \omega^2)^2 + (\gamma_{\rm ph}\omega)^2}\bigr]^2}
\label{sm:eq:chi_CCC}
\end{equation}
\endgroup

which can be fitted to experimental spectra of $\chi''(\omega)$ to determine the parameters $\alpha_\ast$, $\lambda_\ast$, $\mu$, $\Gamma_L$, $g_{LL}$, $\Gamma_Q$, $\omega_Q$, and $\gamma_{\rm ph}$.

Setting all coupling constants to zero reduces the generalized susceptibility to the standard Cole--Cole form \cite{Cole:1941}. Identifying $\lambda_\ast=1/\tau$ and $\chi_0=(\alpha_\ast/\lambda_\ast)^\mu$, we obtain
\begin{align}
\chi_{CC}^{\prime\prime}(\omega)
&= \frac{\alpha_\ast^\mu\omega^\mu\sin\!\Big(\tfrac{\pi\mu}{2}\Big)}
{\bigl[\lambda_\ast^\mu+\omega^\mu\cos\!\Big(\tfrac{\pi\mu}{2}\Big)\bigr]^2
+\bigl[\omega^\mu\sin\!\Big(\tfrac{\pi\mu}{2}\Big)\bigr]^2} \\
&= \chi_0\frac{(\tau\omega)^\mu\sin\!\Big(\tfrac{\pi\mu}{2}\Big)}
{1+2\tau^\mu\omega^\mu\cos\!\Big(\tfrac{\pi\mu}{2}\Big)
+(\tau\omega)^{2\mu}} .
\label{sm:eq:chi_CC}
\end{align}
In the Markovian limit $\mu=1$, this becomes the Debye susceptibility \cite{Debye:1929}
\begin{equation}
\chi_D^{\prime\prime}(\omega)
= \chi_0\frac{\tau\omega}{1+(\omega\tau)^2}.
\label{sm:eq:chi_D_appendix}
\end{equation}

\end{document}